\documentclass[aps,prl,reprint,superscriptaddress,nofootinbib,floatfix,amsmath,amssymb]{revtex4-2}
\usepackage[T1]{fontenc}
\usepackage{amsthm}
\usepackage{xcolor}
\usepackage{tikz}
\usepackage[colorlinks=true,allcolors=blue!55!black]{hyperref}
\usepackage{orcidlink}
\usepackage{thmtools,thm-restate}
\newtheorem{theorem}{Theorem}
\newtheorem{lemma}[theorem]{Lemma}
\newtheorem{fact}[theorem]{Fact}
\newcommand{\tr}{\operatorname{Tr}}
\newcommand{\ket}[1]{\lvert #1\rangle}
\newcommand{\bra}[1]{\langle #1\rvert}
\newcommand{\proj}[1]{\ket{#1}\!\bra{#1}}
\newcommand{\step}[1]{\medskip\noindent\textit{#1.---}}
\newcommand{\D}{\mathcal D}
\newcommand{\C}{\mathbb C}
\newcommand{\R}{\mathbb R}
\newcommand{\bi}{\mathbf i}
\newcommand{\bj}{\mathbf j}
\hypersetup{pdftitle={Disproving the PPT\^{}k Conjecture for Every k: No Fixed Power Breaks Entanglement for All PPT Channels},
pdfauthor={Tomás Correia and Islam Faisal}}
\newif\ifproofinline
\proofinlinefalse
\makeatletter
\let\frontmatter@footnote@produce\frontmatter@footnote@produce@footnote
\makeatother
\begin{document}
\setcounter{secnumdepth}{3}
\title{Disproving the \texorpdfstring{$\text{PPT}^k$}{PPT\textasciicircum k} Conjecture for Every $k$:\\ No Fixed Power Breaks Entanglement for All PPT Channels}
\author{Tom\'as Correia\,\orcidlink{0009-0002-4052-0142}}
\thanks{The authors are listed in alphabetical order of their last names.}
\affiliation{Independent researcher, Delft, The Netherlands, \textup{\href{mailto:thomas.correia.dc@gmail.com}{thomas.correia.dc@gmail.com}}}
\author{Islam Faisal\,\orcidlink{0000-0002-1421-7169}}
\thanks{The authors are listed in alphabetical order of their last names.}
\affiliation{Boston University, Boston, Massachusetts 02215, USA, \textup{\href{mailto:islam@bu.edu}{islam@bu.edu}}}
\date{December 16, 2026}

\begin{abstract}
One iteration of a positive partial transpose (PPT) channel destroys all distillable entanglement. According to the PPT$^k$ conjecture, $k$ iterations destroy all entanglement. The conjecture was posed by Christandl for $k=2$ as the PPT-squared conjecture, and it was recently disproven in that case. We show that the conjecture is false for every $k$. For each $k$, we construct a PPT channel that preserves entanglement for $k$ iterations and breaks it on the next one: $k+1$ iterations map every state to the maximally mixed state. This holds even if each iteration is replaced, independently and with probability $1-p$, by the completely depolarizing channel, provided that the dimension is at least of order $p^{-k}$. For fixed $k$, this order is optimal.

\medskip
{\noindent\textit{AI Use Disclosure.} AI tools assisted in all stages of developing the ideas and writing this manuscript. An initial version appeared as~\cite{preprint}. The authors then substantially rewrote and simplified the results into this manuscript, with the assistance of AI tools. The authors reviewed and edited (in multiple iterations) the present version and take full responsibility for the paper.\par}
\end{abstract}
\maketitle

\section{Introduction}\label{sec:intro}
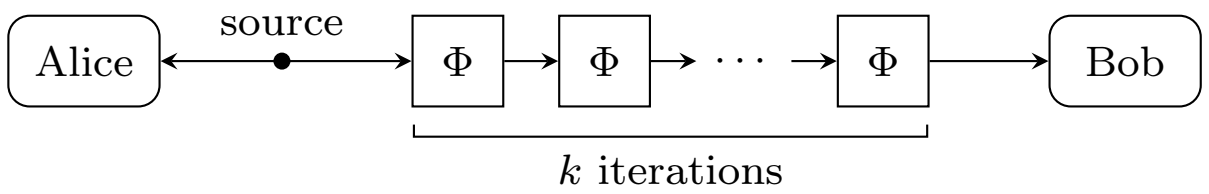
\begin{figure}[h]
\centering
\begin{tikzpicture}[font=\footnotesize,>=stealth,x=0.97cm,y=1cm]
 \node[draw,rounded corners,minimum width=10mm,minimum height=6mm] (A) at (0.55,0.3) {Alice};
 \node[draw,rounded corners,minimum width=10mm,minimum height=6mm] (B) at (7.65,0.3) {Bob};
 \fill (1.9,0.3) circle (1.6pt);
 \node[above] at (1.9,0.36) {source};
 \node[draw,minimum size=6mm] (P1) at (3.1,0.3) {$\Phi$};
 \node[draw,minimum size=6mm] (P2) at (4.1,0.3) {$\Phi$};
 \node (Pd) at (5.05,0.3) {$\cdots$};
 \node[draw,minimum size=6mm] (P3) at (6.0,0.3) {$\Phi$};
 \draw[->] (1.9,0.3) -- (A);
 \draw[->] (1.9,0.3) -- (P1);
 \draw[->] (P1) -- (P2);
 \draw[->] (P2) -- (Pd);
 \draw[->] (Pd) -- (P3);
 \draw[->] (P3) -- (B);
 \draw (2.8,-0.12) -- (2.8,-0.2) -- (6.3,-0.2) -- (6.3,-0.12);
 \node[below] at (4.55,-0.2) {$k$ iterations};
\end{tikzpicture}
\caption{\label{fig:setting}Alice keeps one half of a maximally entangled pair. The other half passes $k$ times through the channel $\Phi$ on its way to Bob.}
\end{figure}

Suppose that Alice prepares two systems in a maximally entangled state. She keeps one system and sends the other one to Bob. On its way, this system passes through the same noisy channel several times, for example through several identical segments of an optical fiber (Fig.~\ref{fig:setting}). After how many iterations of the channel could Alice and Bob lose all their entanglement?

We first recall the notions in this question. A state of two systems is \emph{separable} if it is a mixture of product states, and it is \emph{entangled} otherwise. A \emph{channel} is a completely positive and trace-preserving (CPTP) linear map. A channel is \emph{entanglement breaking} if it destroys all entanglement: whenever it acts on one system of a pair, the pair ends in a separable state~\cite{hsr}. A state $\rho$ of Alice and Bob is \emph{PPT} (it has a positive partial transpose) if $\rho$ is still a density matrix after we transpose Bob's whole system and leave Alice's system unchanged.\footnote{The transposed matrix is always Hermitian with trace one. So it is a density matrix exactly when it is positive semidefinite, and this is the usual definition of a PPT state~\cite{peres}.} The transpose is partial because it acts on one of the two parts of the joint state. A channel is a \emph{PPT channel} if, whenever Bob applies it to his system, the state of Alice and Bob ends up PPT, for every initial state and every dimension of Alice's system (see, e.g., Refs.~\cite[Sec.~I]{cmw} and~\cite[Sec.~1 and Lemma~2.1]{kmp}). Every separable state is PPT~\cite{peres}, so every entanglement-breaking channel is a PPT channel. Some PPT states are entangled~\cite{range,bennett}, so a PPT channel need not break entanglement~\cite[Eqs.~(5)--(7) and Example~1]{bechannels}. But Alice and Bob cannot \emph{distill}\footnote{To distill Bell states, Alice and Bob apply local operations and classical communication (LOCC) to many copies of a state, and they obtain a state that is close to a product of Bell states~\cite{bbpssw}. Its best asymptotic rate is the \emph{distillable entanglement}~\cite[Sec.~I.C]{bdsw}. No PPT state can be distilled~\cite{hhh}, and some states that are not PPT cannot be distilled either~\cite{npt}.} Bell states from copies of a PPT state by LOCC~\cite{hhh}. So one iteration of a PPT channel already destroys all distillable entanglement. How many iterations does it take to destroy all entanglement?

\step{The PPT-squared conjecture}
Christandl posed the \emph{PPT-squared conjecture}, that two PPT iterations are enough to break entanglement~\cite{christandl}. The conjecture comes from the study of \emph{entanglement swapping}\footnote{In entanglement swapping, a station shares one entangled pair with Alice and another with Bob. A joint measurement of its two systems can leave Alice and Bob entangled, although their systems never interacted~\cite{swap}.}~\cite{swap,repeater,ferrara}. Suppose that Alice shares a PPT state with a station, and that the station shares another PPT state with Bob, prepared independently. Can a joint measurement at the station leave Alice and Bob entangled for some outcome of the measurement? The conjecture states that it cannot. It has two versions~[\citenum{christandl}; see, e.g., Ref.~\citenum{cmw}, Sec.~IV.A, and Ref.~\citenum{bauml}, Conjectures~15 and~16]. In the first version, the square $\Phi^2=\Phi\circ\Phi$ of every PPT channel $\Phi$ is entanglement breaking. In the second version, the composition of any two PPT channels is entanglement breaking.

Christandl, M\"uller-Hermes, and Wolf proved that the two versions are equivalent if we allow the dimension of the system that the maps act on to double~\cite[Sec.~IV.A]{cmw}. They also proved the conjecture for PPT channels whose input and output are both qutrits~\cite{cmw}, and Chen, Yang, and Tang proved it independently~\cite{cyt}. With arbitrary input and output dimensions, the conjecture holds if the intermediate system is a qubit~\cite{henryqubit,liu}. Partial results cover an intermediate qutrit~\cite{tomarqt,tomarqtw} and several families of channels~\cite{parksym,anlee,gonzalez,tomarspin,hughes,henryedge}. The four-dimensional case remains under study~\cite{c4,he4}. Recently, OpenAI disproved the conjecture with a PPT channel in dimension 21 whose square is not entanglement breaking~\cite[Theorem~1.3]{openai}. They built it from two PPT maps in dimension ten whose composition is not entanglement breaking~\cite[Theorem~1.2]{openai}. Later work gave algebraic proofs~[\citenum{yang}; \citenum{towell}; \citenum{dbh}, Sec.~S13], two PPT channels in dimension ten with this property~\cite[Theorem~6]{yang}, and lowered the dimension for a single channel~\cite{pullagurla,nicolas,henryipt,c14}. Correia gave a PPT channel $\Phi$ in dimension ten for which $\Phi^2$ is not entanglement breaking and $\Phi^3$ is~\cite{c10}. Although two PPT channels can preserve entanglement, they leave no distillable secret key~\cite{dbh}.

\step{Higher powers}
The \emph{entanglement-breaking index} of a channel $\Phi$ is the least $n\ge1$ for which $\Phi^n$ is entanglement breaking, and it is infinite if there is no such $n$~\cite{dp,lg}. Kennedy, Manor, and Paulsen proved that the powers of a PPT channel approach the set of entanglement-breaking channels~\cite{kmp}. Rahaman, Jaques, and Paulsen proved that the index of every \emph{unital}\footnote{A channel is unital if it maps the maximally mixed state to itself.} PPT channel is finite~\cite{rjp}. Hanson, Rouz\'e, and Stilck Fran\c ca extended this result to PPT channels with a stationary state of full rank\footnote{A state is stationary for a channel if the channel maps it to itself. It has full rank if all its eigenvalues are positive. For a unital channel, the maximally mixed state is such a state.}~\cite{hrf}, and Park proved it for all PPT channels~\cite[Theorem~1.1]{park}. Bhat, Dey, and Saha have since characterized the unital channels with a finite index~\cite{bds}.

How large can the index of a PPT channel be? For PPT channels in dimension $d\ge3$, Turturean and Bao~\cite{bao} and Liu and Qiao~\cite{liu} proved that the index is at most $2(d-1)$. Henry improved this bound to $2d-3$, and to $d-1$ for channels whose Choi matrices are invariant under both partial transposes~\cite{henry,henryipt}. In certain families, three iterations suffice in every dimension~\cite{park}. Henry gave open families of triples of PPT channels, in every dimension $d\ge6$, whose composition is entanglement breaking~\cite{henrytriple}. All the general bounds grow with the dimension. So every PPT channel eventually breaks entanglement, but the number of iterations it needs might grow with the dimension. This leads to the following question.
\begin{center}
\emph{Is there a number $k$ such that $\Phi^k$ is entanglement\\ breaking for every PPT channel $\Phi$, in every dimension?}
\end{center}
The \emph{$\mathrm{PPT}^k$ conjecture} (see, e.g., Ref.~\cite[Sec.~3]{hrf}) is the statement that a given $k$ has this property. For $k=2$ it is the PPT-squared conjecture recently disproven by OpenAI~\cite[Theorem~1.3]{openai}.

The answer is no. For every $k$, we construct a PPT channel $\Phi$ for which $\Phi^k$ is not entanglement breaking (Theorem~\ref{thm:main}). This paper replaces Correia's initial preprint~\cite{preprint}, which first disproved the $\mathrm{PPT}^k$ conjecture for every $k\ge3$, with a longer construction. Besides disproving the conjecture, our construction has two more properties. First, our channel is unital, and it loses all information about its input on the very iteration that breaks the entanglement: $\Phi^{k+1}$ maps every state to the maximally mixed state. Second, our construction preserves entanglement for $k$ iterations even if every iteration is replaced, independently and with probability $1-p$, by the \emph{completely depolarizing channel} $\D$,\footnote{The completely depolarizing channel maps every state to the maximally mixed state.} that is, if the mixture $p\,\Phi+(1-p)\,\D$ is iterated instead of $\Phi$, provided that the dimension is at least of order $p^{-k}$. By a result of Lami and Giovannetti~\cite{lg}, no channel can do this in a dimension of smaller order (Theorem~\ref{thm:lower}).

\step{Main result}
To state our result precisely, we write $M_d$ for the complex $d\times d$ matrices, and $\D(Z)=\tr(Z)\,I/d$ for the completely depolarizing channel on $M_d$. For a channel $\Phi$ on $M_d$ and a probability $p$, let
\begin{equation}
 \Phi_p=p\,\Phi+(1-p)\,\D .
 \label{eq:phip}
\end{equation}
One iteration of $\Phi_p$ is an iteration of $\Phi$ with probability $p$, and otherwise the system is replaced by the maximally mixed state. For $p=1$ there is no added noise, and $\Phi_1=\Phi$.

\begin{restatable}{theorem}{mainthm}\label{thm:main}
Let $k\ge1$ be an integer. There is a number $C_k$ such that for every integer $d\ge C_k$ there is a unital PPT channel $\Phi$ on $M_d$ with the following two properties.
\begin{enumerate}
 \item[(a)] The channel $\Phi_p^k$ is not entanglement breaking for every $0<p\le1$ with $d\,p^k\ge C_k$.
 \item[(b)] $\Phi_p^{k+1}=\D$ for every $0<p\le1$.
\end{enumerate}
\end{restatable}

The channel $\Phi$ does not depend on $p$. For $p=1$, we get in every dimension $d\ge C_k$ a PPT channel $\Phi$ for which $\Phi^k$ is not entanglement breaking. So the $\mathrm{PPT}^k$ conjecture is false. For every $p$ with $d\,p^k\ge C_k$, the entanglement-breaking index of $\Phi_p$ is exactly $k+1$. For a given $p$, this covers every dimension $d\ge C_k\,p^{-k}$.

\step{Structure of the paper}
We first give an overview of the method in Sec.~\ref{sec:overview}. We then introduce the preliminaries in Sec.~\ref{sec:prelim} and the entanglement test in Sec.~\ref{sec:test}, and we prove Theorem~\ref{thm:main} in Sec.~\ref{sec:construction}. In Sec.~\ref{sec:discussion} we derive three consequences of this theorem.\ifproofinline\else{} The Appendix contains the proof of our main lemma (Lemma~\ref{lem:chain}).\fi

\section{Overview of the method}\label{sec:overview}
We first construct $k$ different PPT maps $\Theta_1,\dots,\Theta_k$ whose composition $G=\Theta_k\circ\dots\circ \Theta_1$ preserves entanglement (Lemma~\ref{lem:chain} in Sec.~\ref{sec:construction}). These maps need not preserve the trace. To show that $G$ preserves entanglement, we use a test that we state in Sec.~\ref{sec:test}, after the preliminaries of Sec.~\ref{sec:prelim}. Then we combine the maps into one channel $\Phi$ and prove Theorem~\ref{thm:main}, also in Sec.~\ref{sec:construction}. In this section we explain the main ideas.

\textbf{The entanglement test.} To prove that a state $\rho$ of Alice and Bob is entangled, we use the following criterion.
\begin{fact}[Horodecki's range criterion~{\cite[Theorem~2]{range}}]\label{fact:range}
If a state $\rho$ of Alice and Bob is separable, then
\[
 \rho=\sum_n p_n\,\proj{v_n}\otimes\proj{w_n}
\]
for some probabilities $p_n$ and unit vectors $\ket{v_n}$ and $\ket{w_n}$ such that every product vector $\ket{v_n}\otimes\ket{w_n}$ lies in the range of $\rho$.\footnote{\label{fn:range}The range of $\rho$ is the span of its eigenvectors with nonzero eigenvalue, and the kernel of $\rho$ is the span of those with eigenvalue zero. The two subspaces are orthogonal.}
\end{fact}
Suppose that $\rho$ is separable as in Fact~\ref{fact:range}, and that a product vector $\ket u\otimes\ket x$ lies in the kernel\textsuperscript{\ref{fn:range}} of $\rho$, which means that Alice's measurement outcome $\ket u$ and Bob's outcome $\ket x$ never occur together. Then $\langle x|w_n\rangle=0$ for every $n$ with $\langle u|v_n\rangle\ne0$. We fix finitely many subspaces of Bob's Hilbert space, with orthogonal projections $Q_1,\dots,Q_m$,\footnote{The subspaces do not depend on the mixture. In our construction, their number $m$ depends only on the number $k$ of maps. The subspaces may overlap, so the projections $Q_j$ need not be orthogonal to each other.} such that, for every possible vector $\ket{v_n}$, this makes $\ket{w_n}$ orthogonal to one of the subspaces. Let $\rho_B$ be Bob's reduced state. In Lemma~\ref{lem:test}, we will see that the numbers $\tr[(I-Q_j)\rho_B]$ add up to at least $1$ if $\rho$ is separable [Eq.~\eqref{eq:test}], so if they add up to less than $1$, then $\rho$ is entangled. This is our test for entanglement.

\textbf{The chain of maps.} In Lemma~\ref{lem:chain}, we show by induction on $k$ that there is a chain of $k$ PPT maps $\Theta_1,\dots,\Theta_k$ whose composition $G=\Theta_k\circ\dots\circ\Theta_1$ preserves entanglement. For every $k$, we prove that $G$ preserves entanglement with the entanglement test of Lemma~\ref{lem:test}. Suppose that we already have such a chain of $k$ maps. We describe $G$ by its \emph{Choi matrix}. For a linear map $\Lambda$ from the $d\times d$ matrices to the $d'\times d'$ matrices, this is the matrix
\begin{equation}
 J_\Lambda=\sum_{i,j=1}^d\ket i\!\bra j\otimes \Lambda(\ket i\!\bra j)
 \label{eq:choi}
\end{equation}
on $\C^d\otimes\C^{d'}$, where $\ket1,\dots,\ket d$ is the standard basis of $\C^d$. Let $\rho=J_G/\tr J_G$ be the normalized Choi matrix of $G$. Up to normalization, it is the state that Alice and Bob share after Bob's half of a maximally entangled state has passed through $G$.

\begin{figure}[!ht]
\centering
\begin{tikzpicture}[font=\footnotesize,>=stealth,x=0.97cm,y=1cm]
 \tikzset{box/.style={draw,minimum width=6.5mm,minimum height=5mm,inner sep=1pt},
          party/.style={draw,rounded corners=3pt,minimum width=9mm,minimum height=5mm}}
 \node at (-0.1,3.75) {(a)};
 \node[party] (A) at (0.55,3.2) {Alice};
 \fill (1.35,3.2) circle (1.2pt);
 \node[box] (T1) at (2.7,3.2) {$\Theta_1$};
 \node (Td) at (3.6,3.2) {$\cdots$};
 \node[box] (Tk) at (4.5,3.2) {$\Theta_k$};
 \node[party] (B) at (7.75,3.2) {Bob};
 \draw[->] (1.35,3.2) -- (A);
 \draw[->] (1.35,3.2) -- node[above] {$d_0$} (T1);
 \draw[->] (T1) -- (Td);
 \draw[->] (Td) -- (Tk);
 \draw[->] (Tk) -- node[above] {$d_k$} (B);
 \draw ([yshift=2pt]T1.north west) -- ([yshift=5pt]T1.north west) -- ([yshift=5pt]Tk.north east) -- ([yshift=2pt]Tk.north east);
 \node[above=-1pt] at (3.6,3.62) {$G$};
 \node at (-0.1,2.5) {(b)};
 \node[party,minimum height=22mm] (A2) at (0.55,1.1) {Alice};
 \node[box,minimum height=22mm,minimum width=10mm] (N) at (5.85,1.1) {$\Theta_{k+1}$};
 \foreach \y/\l in {1.95/1,1.25/2,0.25/n}{
  \fill (1.35,\y) circle (1.2pt);
  \node[box] (U1\l) at (2.7,\y) {$\Theta_1$};
  \node (Ud\l) at (3.6,\y) {$\cdots$};
  \node[box] (Uk\l) at (4.5,\y) {$\Theta_k$};
  \draw[->] (1.35,\y) -- (A2.east |- 0,\y);
  \draw[->] (1.35,\y) -- node[above=-1pt] {copy $\l$} (U1\l);
  \draw[->] (U1\l) -- (Ud\l);
  \draw[->] (Ud\l) -- (Uk\l);
  \draw[->] (Uk\l) -- (N.west |- 0,\y);
 }
 \node at (2.7,0.82) {$\vdots$};
 \node at (4.5,0.82) {$\vdots$};
 \node[party] (B2) at (7.75,1.1) {Bob};
 \draw[->] (N) -- node[above] {$d_{k+1}$} (B2);
 \node at (2.7,-0.3) {$\Theta_1^{\otimes n}$};
 \node at (4.5,-0.3) {$\Theta_k^{\otimes n}$};
 \node at (1.85,-0.3) {$d_0^{\,n}$};
 \node at (5.1,-0.3) {$d_k^{\,n}$};
 \draw (2.365,-0.55) -- (2.365,-0.63) -- (4.835,-0.63) -- (4.835,-0.55);
 \node[below=-1pt] at (3.6,-0.63) {$G^{\otimes n}$};
 \draw ([yshift=2pt]U11.north west) -- ([yshift=5pt]U11.north west) -- ([yshift=5pt]N.north east) -- ([yshift=2pt]N.north east);
 \node[above=-1pt] at (4.365,2.38) {$G'$};
\end{tikzpicture}
\caption{\label{fig:step}The induction step. (a) A chain of $k$ maps. Bob's half of a maximally entangled pair of systems of dimension $d_0$ passes through $\Theta_1,\dots,\Theta_k$, where $\Theta_i$ maps a system of dimension $d_{i-1}$ to a system of dimension $d_i$. The bracket marks their composition $G=\Theta_k\circ\dots\circ\Theta_1$. Up to normalization, Alice and Bob then share the state $\rho$ on $\C^{d_0}\otimes\C^{d_k}$. (b) The new chain of $k+1$ maps. A copy is one such pair together with its own chain, so before the last map the $n$ copies are in the state $\rho^{\otimes n}$. For $1\le i\le k$, the $i$th map of the new chain is $\Theta_i^{\otimes n}$, which applies $\Theta_i$ to every copy and maps a system of dimension $d_{i-1}^{\,n}$ to a system of dimension $d_i^{\,n}$. The lower bracket marks the first $k$ maps of the new chain, whose composition $G^{\otimes n}$ applies $G$ to every copy. The last map $\Theta_{k+1}$ acts on Bob's $n$ systems together, and its output has the dimension $d_{k+1}$. The upper bracket marks the new composition $G'=\Theta_{k+1}\circ G^{\otimes n}$. The numbers $n$ and $d_{k+1}$ depend only on $k$ (Step~3 of the proof of Lemma~\ref{lem:chain}). In the first step, from $k=0$ to $k=1$, there are no earlier maps and $\rho$ is the Bell state. Then $n=24$ and $d_1=321$.}
\end{figure}
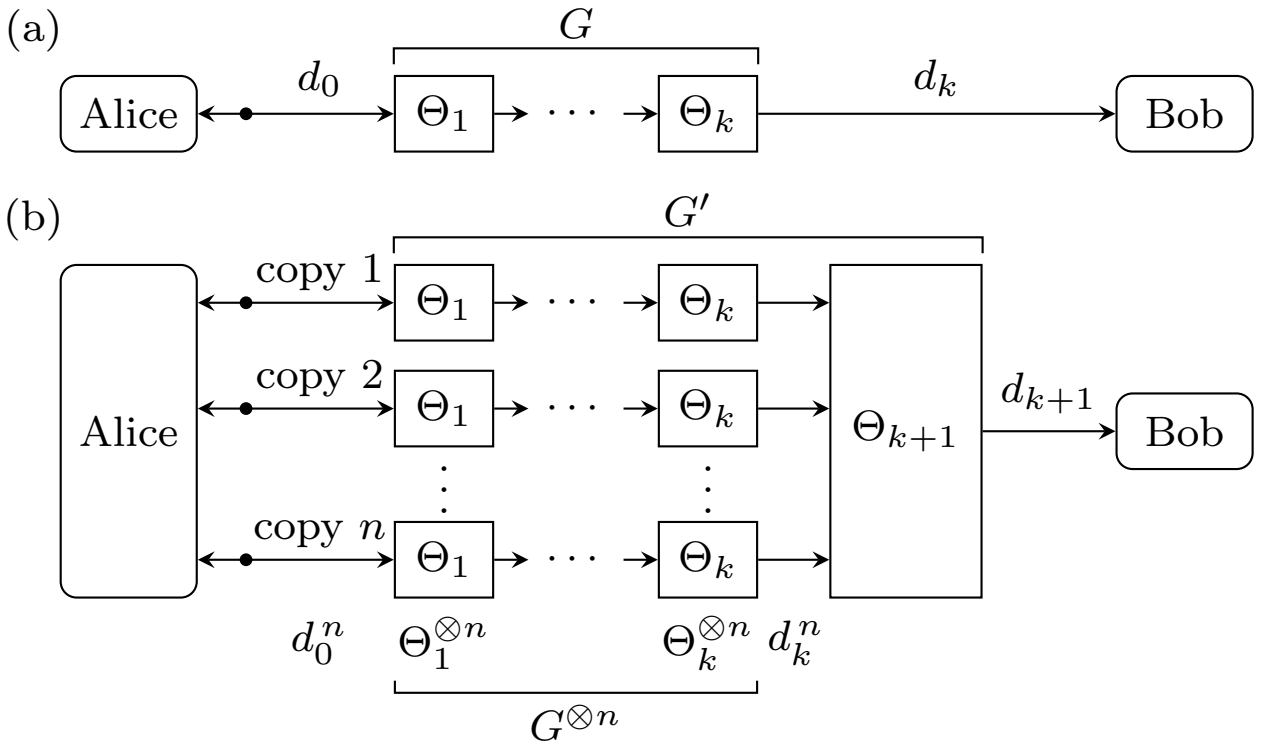

\textbf{The induction step.} Suppose that the kernel of $\rho$ contains the product vectors that the test needs, and that the numbers $\tr[(I-Q_j)\rho_B]$ are as small as we want. We look for one more PPT map $\Theta_{k+1}$, acting on Bob's systems of several copies of $\rho$ (Fig.~\ref{fig:step}). In the new chain, each of the first $k$ maps is replaced by a tensor power of itself, with one factor for every copy, and $\Theta_{k+1}$ comes last. So the new composition is
\[
 G'=\Theta_{k+1}\circ(G\otimes\dots\otimes G) ,
\]
and we write $\rho'$ for its normalized Choi matrix. We need the same two properties of the entanglement test in Lemma~\ref{lem:test} for $\rho'$.

\textbf{The new map.} The map $\Theta_{k+1}$ acts on Bob's systems of all the copies, and the difficulty is that it must keep enough product vectors in the kernel. We start with the product vectors from the inductive hypothesis. If $\ket u\otimes\ket x$ lies in the kernel of $\rho\propto J_G$, then on several copies every vector that has this product on one of the copies lies in the kernel as well. With such vectors we form subspaces $S_1,\dots,S_C$ of Bob's systems [Eq.~\eqref{eq:label}].\footnote{In the proof these subspaces carry two indices, $S_{h,l}$ with $1\le h,l\le r$, so $C=r^2$. Here $r$ is the number of vectors in each set of Lemma~\ref{lem:induction}, and it depends only on $k$. In this overview we describe one such family of subspaces. The map of the Appendix combines several families, one for every group of copies and every way to assign the subspaces of the test to the copies of the group (Step~3 of the proof).} In Lemma~\ref{lem:copies}, we prove that all vectors of one subspace $S_c$ lie in the kernel together with the same vector of Alice. We also form matrices $R_1,\dots,R_C$ such that every $R_c$ acts within $S_c$. To see how they act, think of a measurement of Bob in two rounds. Bob first measures one copy and finds an outcome $h$. Then he measures a second copy, which he chooses according to $h$, and finds an outcome $l$. The label $c$ stands for the pair $(h,l)$. If the vectors of each of these two measurements are orthogonal, then $R_c$ is the projection that belongs to the pair of outcomes $c$. This is the case in the first step of the induction. In the later steps the vectors need not be orthogonal. The matrices $R_c$ then take the place of the projections. They are real and symmetric, but they need not be positive semidefinite. They add up to the identity, up to a remainder that has small weight in Bob's reduced state [Eq.~\eqref{eq:split}]. Let $Z$ denote the input of the map $\Theta_{k+1}$, which is a matrix on Bob's systems of all the copies. Then, up to this remainder, the numbers $\tr(R_cZ)$ split the trace of $Z$ into $C$ parts, one for every subspace. Some of these parts can be negative even if $Z$ is positive semidefinite.

Consider first the map that sends $Z$ to the diagonal matrix with the entries $\tr(R_cZR_c)$, which are nonnegative if $Z$ is positive semidefinite,
\[
 Z\ \longmapsto\
 \begin{pmatrix}\tr(R_1ZR_1)&&\\&\ddots&\\&&\tr(R_CZR_C)\end{pmatrix}
 \begin{matrix}\leftarrow\ \text{within }S_1\\\vphantom{\ddots}\\\leftarrow\ \text{within }S_C\end{matrix}
\]
As the arrows indicate, the entry at the output coordinate $c$ depends only on the part of $Z$ within $S_c$. So every new coordinate vector $\ket c$ gives a product vector in the kernel of the new state, which is what we need. But the new state then has the form $\sum_c\sigma_c\otimes\proj c$ with positive semidefinite matrices $\sigma_c$, so it is separable. A channel that measures Bob's systems and records only the outcome has this diagonal form, and it is entanglement breaking~\cite[Theorem~2]{hsr}. Our map $\Psi$ therefore keeps entries off the diagonal as well [Eq.~\eqref{eq:psi}]. For the entry at $(c,c')$, the choice $\tr(R_cZR_{c'})$ gives a completely positive map with the same diagonal,
\[
 Z\ \longmapsto\
 \begin{pmatrix}\tr(R_1ZR_1)&\cdots&\tr(R_1ZR_C)\\\vdots&\ddots&\vdots\\\tr(R_CZR_1)&\cdots&\tr(R_CZR_C)\end{pmatrix} .
\]
The blocks of its Choi matrix are the products $R_cR_{c'}$. In general these products are not symmetric. Then the Choi matrix is not invariant under partial transposition, and the map need not be a PPT map.

\textbf{The noise.} In Lemma~\ref{lem:noise} we replace the blocks $R_cR_{c'}$ by symmetric matrices $P_{cc'}$. The difference is noise that we add to the map. With the noise, the Choi matrix of $\Psi$ is positive semidefinite and invariant under partial transposition, so $\Psi$ is a PPT map by Fact~\ref{fact:ipt}(c). We choose the noise with two more properties. First, the noise on the coordinate $c$ acts within $S_c$, so the coordinate vectors still give product vectors in the kernel. Second, the noise does not change the sum of the blocks along any row. With the remainder included, the blocks in the row $c$ add up to $R_c$, and the matrices $R_c$ add up to the identity. This gives the sums in Eq.~\eqref{eq:sums}.

The map $\Psi$ has one more output coordinate $\ket0$, which receives the trace of $Z$. Because of the sums in Eq.~\eqref{eq:sums}, a combination $\ket{x_0}$ of $\ket0$ and the other coordinate vectors lies in the kernel of Bob's new reduced state [Eq.~\eqref{eq:x0}]. So $\ket{x_0}$ lies in the kernel of the new state together with every vector of Alice. Finally we rescale Bob's coordinates (Step~5 of the proof). After the rescaling, almost all of Bob's reduced state $\rho'_B$ lies on the vector $\ket0$. Each new subspace contains its own rescaled vector $\ket{x_0}$ and some of the coordinate vectors $\ket c$. We remove the part of the rescaled vector along these coordinate vectors, and we get a vector of the same subspace that is close to $\ket0$. Then the numbers $\tr[(I-Q'_j)\rho'_B]$ are small again, where the $Q'_j$ are the projections onto the new subspaces.

\textbf{The channel.} With the maps $\Theta_1,\dots,\Theta_k$ at hand, we combine them into the channel $\Phi$ of Theorem~\ref{thm:main}. We place the spaces of the maps side by side, and a map $\Theta$ moves the content of each space to the next one with the map $\Theta_i$ [Eq.~\eqref{eq:ladder} and Fig.~\ref{fig:channel}(a)]. So $\Theta^k$ acts as $G$ on the first space, and $\Theta^{k+1}=0$. From $\Theta$ we build a map $N$ with $N^{k+1}=0$ that maps the identity to zero and every matrix to a matrix of trace zero [Eq.~\eqref{eq:root} and Fig.~\ref{fig:channel}(b)]. Our channel is $\Phi=\D+\frac14N$, where $\D$ is the completely depolarizing channel. The weight $\frac14$ is small enough that $\Phi$ is still a PPT channel. For every $j\ge1$ we get $\Phi^j=\D+4^{-j}N^j$ [Eq.~\eqref{eq:powers}]. So $\Phi^k$ still contains a weak copy of $G$ [Eq.~\eqref{eq:corner}], which keeps the Choi matrix of $\Phi^k$ entangled if the dimension is large, and $\Phi^{k+1}=\D$.

\section{Preliminaries}\label{sec:prelim}
This section fixes the notation and the standard facts that we use in the rest of the paper.

\step{Notation}
We write $M_d$ for the complex $d\times d$ matrices and $\ket{u,x}=\ket u\otimes\ket x$. For qubits we label the standard basis by $0$ and $1$. Vectors need not have norm one. We write $Z\succeq0$ if the matrix $Z$ is positive semidefinite, and $Z\succeq Z'$ if $Z-Z'\succeq0$. Alice's Hilbert space is $A$ and Bob's is $B$. We also use the notions of Sec.~\ref{sec:intro} for matrices that are not normalized. A positive semidefinite matrix on $A\otimes B$ is separable if it is a sum of matrices of the form $\proj v\otimes\proj w$, and it is entangled otherwise.

\begin{fact}[{\cite[Propositions~6.3 and~6.8]{watrous}}]\label{fact:closed}
The separable matrices on $A\otimes B$ form a closed convex set.
\end{fact}

\step{Maps and their Choi matrices}
Let $\Lambda$ be a linear map from $M_d$ to $M_{d'}$, and let $J_\Lambda$ be its Choi matrix [Eq.~\eqref{eq:choi}]. If $\Lambda$ is a channel, then $J_\Lambda/d$ is the state that Alice and Bob share when Bob's half of the maximally entangled state $\sum_i\ket{i,i}/\sqrt d$ has passed through $\Lambda$. We use the following two standard facts.

\begin{fact}[Choi's theorem~{[\citenum{choi}; \citenum{watrous}, Theorem~2.22]}]\label{fact:choi}
The map $\Lambda$ is completely positive if and only if $J_\Lambda\succeq0$.
\end{fact}

\begin{fact}[Horodecki, Shor, and Ruskai~{\cite[Theorem~4]{hsr}}]\label{fact:eb}
A channel $\Lambda$ is entanglement breaking if and only if $J_\Lambda$ is separable.
\end{fact}

The partial transpose of $J_\Lambda$ is the Choi matrix of the map $Z\mapsto\Lambda(Z)^T$. So by Fact~\ref{fact:choi}, a channel $\Lambda$ is a PPT channel exactly when the partial transpose of $J_\Lambda$ is positive semidefinite. A \emph{PPT map} is a completely positive map $\Lambda$ with this property. It need not preserve the trace. In formulas, a map $\Lambda$ is unital if $\Lambda(I)=I$.

We say that a matrix on $\C^d\otimes\C^{d'}$ is \emph{invariant under partial transposition}\footnote{For a completely positive map $\Lambda$ whose Choi matrix has this property we have $T\circ\Lambda=\Lambda$, where $T$ is the transpose, because the two maps have the same Choi matrix. So if Bob applies $\Lambda$ to his system, transposing Bob's system leaves the state of Alice and Bob unchanged.} if it does not change when we transpose the first factor only, and also does not change when we transpose the second factor only. Correia calls this property IPT~\cite{c14,c10,preprint}. The Choi matrices of the maps $\Theta_i$ of Lemma~\ref{lem:chain} and of our channels $\Phi_p$ have this property. We use three consequences of the definition.

\begin{fact}[Invariance under partial transposition]\label{fact:ipt}
Let $J$ and $J'$ be Hermitian matrices that are invariant under partial transposition.
\begin{enumerate}
 \item[(a)] The matrix $J$ is real and symmetric, and so are its two partial traces.
 \item[(b)] The direct sum $J\oplus J'$ and the tensor product $J\otimes J'$ are invariant under partial transposition, and so is $(I\otimes L)J(I\otimes L^T)$ for every real matrix $L$.
 \item[(c)] If $J$ is the Choi matrix of a completely positive map $\Lambda$, then $\Lambda$ is a PPT map.
\end{enumerate}
\end{fact}

In (b), the first factor of $J\oplus J'$ is the direct sum of the two first factors, and the first factor of $J\otimes J'$ is the tensor product of the two first factors. The second factors are formed in the same way. The matrix $J\oplus J'$ is zero on the two mixed products, of the first factor of one matrix with the second factor of the other. All three statements follow directly from the definition. For (a), the two partial transpositions together give the full transposition, so $J^T=J$. Since $J$ is Hermitian, it is real. A partial trace of a real symmetric matrix is real and symmetric. For (b), a partial transposition acts separately on every block of the direct sum and on every factor of the tensor product, and the transpose of $LZL^T$ is $LZ^TL^T$. For (c), the partial transpose of $J_\Lambda$ is $J_\Lambda$ itself, which is positive semidefinite.

\section{A test for entanglement}\label{sec:test}
In this section we state and prove the entanglement test of Sec.~\ref{sec:overview}.

\step{Excluded vectors}
In Sec.~\ref{sec:overview} we used product vectors in the kernel of a state. We now give them a name. Let $\rho$ be a positive semidefinite matrix on $A\otimes B$. We say that a vector $\ket x\in B$ is \emph{excluded} for a vector $\ket v\in A$ if there is a vector $\ket u\in A$ with
\begin{equation}
 \langle u|v\rangle\ne 0\quad\text{and}\quad \bra{u,x}\rho\ket{u,x}=0 .
 \label{eq:zero}
\end{equation}
Since $\rho\succeq0$, the second condition means that $\ket{u,x}$ lies in the kernel of $\rho$. So Alice's outcome $\ket u$ and Bob's outcome $\ket x$ never occur together. Different vectors $\ket x$ may need different vectors $\ket u$.

\begin{lemma}[Test for entanglement]\label{lem:test}
Let $\rho$ be a positive semidefinite matrix on $A\otimes B$, and let $\rho_B=\tr_A\rho$. Let $X_1,\dots,X_m$ be finite sets of vectors in $B$, and let $Q_j$ be the orthogonal projection onto the span of $X_j$. Suppose that for every nonzero $\ket v\in A$ there is a $j$ such that every vector in $X_j$ is excluded for $\ket v$. If $\rho$ is separable, then
\begin{equation}
 \sum_{j=1}^m\tr[(I-Q_j)\rho_B]\ge\tr\rho .
 \label{eq:test}
\end{equation}
\end{lemma}
\begin{proof}
If $\rho=0$, there is nothing to prove. Otherwise $\rho/\tr\rho$ is a separable state, and we write it as in Fact~\ref{fact:range}, with probabilities $p_n$ and unit vectors $\ket{v_n}$ and $\ket{w_n}$. Every vector $\ket{v_n,w_n}$ lies in the range of $\rho$. Fix $n$, and let $j_n$ be an index such that every vector in $X_{j_n}$ is excluded for $\ket{v_n}$. Let $\ket x\in X_{j_n}$, and let $\ket u$ be as in Eq.~\eqref{eq:zero} for $\ket v=\ket{v_n}$. Then $\ket{u,x}$ lies in the kernel of $\rho$. The kernel of $\rho$ is orthogonal to its range, so $\langle u|v_n\rangle\,\langle x|w_n\rangle=0$. Since $\langle u|v_n\rangle\ne0$, we get $\langle x|w_n\rangle=0$. Hence $\ket{w_n}$ is orthogonal to the span of $X_{j_n}$, that is, $(I-Q_{j_n})\ket{w_n}=\ket{w_n}$. So
\[
 \sum_{j=1}^m\bra{w_n}(I-Q_j)\ket{w_n}\ge1 ,
\]
because the term with $j=j_n$ equals $1$ and the other terms are nonnegative. Bob's reduced matrix is $\rho_B=\tr\rho\,\sum_np_n\proj{w_n}$. We multiply the inequality by $p_n\tr\rho$ and add over $n$, and we get Eq.~\eqref{eq:test}.
\end{proof}

\step{Example: the Bell state}
Let $\rho$ be the Bell state $\proj\phi$ of two qubits, where $\ket\phi=(\ket{0,0}+\ket{1,1})/\sqrt2$. Take the two sets
\begin{equation}
 X_1=\{\ket0,\ \ket1\},\qquad X_2=\{\ket0+\ket1,\ \ket0-\ket1\}.
 \label{eq:bell}
\end{equation}
For a nonzero real vector $\ket x$, let $\ket u$ be a nonzero real vector orthogonal to $\ket x$. Then $\langle u,x|\phi\rangle=0$, and $\langle u|v\rangle\ne0$ unless $\ket v$ is a multiple of $\ket x$. So each of the four vectors $\ket x$ in Eq.~\eqref{eq:bell} is excluded for every nonzero $\ket v$ that is not a multiple of it. A nonzero $\ket v$ is a multiple of at most one of the four vectors, so all vectors of $X_1$ or all vectors of $X_2$ are excluded for $\ket v$. Both sets span $\C^2$, so the left side of Eq.~\eqref{eq:test} is $0$, while $\tr\rho=1$. Hence the Bell state is entangled by Lemma~\ref{lem:test}. This example is the start of the induction in Sec.~\ref{sec:construction}.

\section{The construction}\label{sec:construction}
In this section we construct the channel in two parts. We first state the lemma that gives the chain of $k$ maps, and then we combine these maps into one channel and prove our main theorem.

\step{A chain of $k$ PPT maps}
In the next lemma, the maps may differ from each other, and they need not preserve the trace.

\begin{restatable}[A chain of $k$ maps]{lemma}{chainlemma}\label{lem:chain}
For every integer $k\ge1$ there are dimensions $d_0,\dots,d_k$ and completely positive maps $\Theta_i$ from $M_{d_{i-1}}$ to $M_{d_i}$, for $1\le i\le k$, with the following two properties. The Choi matrix of every $\Theta_i$ is invariant under partial transposition. The Choi matrix of the composition $G=\Theta_k\circ\dots\circ \Theta_1$ is entangled.
\end{restatable}

\ifproofinline
We prove Lemma~\ref{lem:chain} by induction on $k$.
\else
We prove Lemma~\ref{lem:chain} in the Appendix by induction on $k$.
\fi The induction starts from the Bell state with the sets of Eq.~\eqref{eq:bell}. The induction step is the one that we described in Sec.~\ref{sec:overview}. Correia's induction is in Sec.~7 of Ref.~\cite{preprint}.

\ifproofinline
\step{Proof of Lemma~\ref{lem:chain}}
We prove a stronger statement by induction. For maps $\Theta_1,\dots,\Theta_k$ as in Lemma~\ref{lem:chain} we write $A=\C^{d_0}$ for Alice's space and $B=\C^{d_k}$ for Bob's space, $G=\Theta_k\circ\dots\circ \Theta_1$, and $\rho=J_G/\tr J_G$. For $k=0$ there are no maps, and $G$ is the identity map on $M_{d_0}$.

\begin{lemma}\label{lem:induction}
Let $k\ge0$ be an integer. There are integers $m,r\ge1$ and dimensions $d_0,\dots,d_k$ with the following property. For every $\epsilon>0$ there are completely positive maps $\Theta_i$ from $M_{d_{i-1}}$ to $M_{d_i}$, for $1\le i\le k$, whose Choi matrices are invariant under partial transposition and whose composition $G$ is not zero, and sets $X_1,\dots,X_m$, each of $r$ linearly independent real vectors in $B$, such that
\begin{enumerate}
 \item[(a)] for every nonzero $\ket v\in A$ there is a $j$ such that every vector in $X_j$ is excluded for $\ket v$, and
 \item[(b)] $\tr[(I-Q_j)\rho_B]\le\epsilon$ for every $j$, where $Q_j$ is the orthogonal projection onto the span of $X_j$.
\end{enumerate}
\end{lemma}

Lemma~\ref{lem:chain} follows if we take $\epsilon<1/m$. Then the left side of Eq.~\eqref{eq:test} is at most $m\epsilon<1=\tr\rho$, so $\rho$ is entangled by Lemma~\ref{lem:test}.

For $k=0$ and $d_0=2$, the state $\rho$ is the Bell state. The two sets of Eq.~\eqref{eq:bell} have the properties (a) and (b) for every $\epsilon$, with $m=r=2$, as we showed after Lemma~\ref{lem:test}. Now suppose that Lemma~\ref{lem:induction} holds for $k$ maps, with the numbers $m$ and $r$. We fix $\epsilon>0$, and we let $\rho$ and $X_1,\dots,X_m$ be as in the lemma. We will construct a completely positive map $\Psi$ that acts on Bob's systems of $n$ copies of $\rho$. The $k+1$ new maps will be $\Theta_1^{\otimes n},\dots,\Theta_k^{\otimes n}$ and a map $\Theta_{k+1}$ that we obtain from $\Psi$ in Step~5. So the new composition is $G'=\Theta_{k+1}\circ G^{\otimes n}$. The Choi matrices of the tensor powers are invariant under partial transposition by Fact~\ref{fact:ipt}(b). With $\Psi$ in the place of $\Theta_{k+1}$, the Choi matrix of the composition is proportional to
\begin{equation}
 \tilde\rho=(I\otimes\Psi)(\rho^{\otimes n}),
 \label{eq:newstate}
\end{equation}
where $I\otimes\Psi$ applies $\Psi$ to Bob's $n$ systems and leaves Alice's $n$ systems unchanged. Here and below we write Alice's systems first.
The construction of $\Psi$ and of the new sets has five steps.

\step{Step 1: excluded vectors on $r+1$ copies}
We take $r+1$ of the copies and number them $0,1,\dots,r$. An \emph{assignment} $s=(s_0,\dots,s_r)$ is a choice of one of the sets for every one of these copies: the copy $h$ gets the set $X_{s_h}$. We write $\ket{x_1},\dots,\ket{x_r}$ for the vectors of the set of copy $0$, and $\ket{y^h_1},\dots,\ket{y^h_r}$ for the vectors of the set of copy $h\ge1$. For every $\bi=(i_0,i_1,\dots,i_r)$ with entries between $1$ and $r$, let
\begin{equation}
 \ket{a_\bi}=\ket{x_{i_0}}\otimes\ket{y^1_{i_1}}\otimes\dots\otimes\ket{y^r_{i_r}} .
 \label{eq:basis}
\end{equation}
These $r^{r+1}$ vectors are real and linearly independent. They span the range of the projection $Q=Q_{s_0}\otimes\dots\otimes Q_{s_r}$. For $1\le h,l\le r$ we define the subspace
\begin{equation}
 S_{h,l}=\operatorname{span}\{\ket{a_\bi}:\ i_0=h\ \text{or}\ i_h=l\} .
 \label{eq:label}
\end{equation}

Figure~\ref{fig:copies} shows these copies and one of these subspaces for $r=3$.

\begin{figure}[!ht]
\centering
\begin{tikzpicture}[font=\footnotesize,>=stealth,x=0.97cm,y=1cm]
 \tikzset{cell/.style={draw,minimum width=7.4mm,minimum height=6mm,inner sep=0pt}}
 \node[anchor=east] at (2.6,2.0) {copy $0$};
 \node[cell] (x1) at (3.4,2.0) {$\ket{x_1}$};
 \node[cell,fill=gray!30] (x2) at (4.2,2.0) {$\ket{x_2}$};
 \node[cell] (x3) at (5.0,2.0) {$\ket{x_3}$};
 \foreach \h/\c in {1/1.3,2/4.2,3/7.1}{
  \foreach \l/\dx in {1/-0.8,2/0,3/0.8}{
   \node[cell] (y\h\l) at (\c+\dx,0.4) {$\ket{y^{\h}_{\l}}$};
  }
  \node at (\c,-0.15) {copy $\h$};
  \draw[->] (x\h.south) -- (\c,0.75);
 }
 \node[cell,fill=gray!30] at (3.4,0.4) {$\ket{y^{2}_{1}}$};
 \node[above] at (4.2,2.32) {probability zero with $\ket{u_2}$};
 \draw (3.4,0.08) -- (3.4,-0.5);
 \node[anchor=north] at (3.4,-0.48) {probability zero with $\ket{u^2_1}$};
\end{tikzpicture}
\caption{\label{fig:copies}The copies of Step~1 for $r=3$. Every vector $\ket{x_h}$ of copy $0$ has its own copy $h$, because we choose the set of copy $h$ after the vector $\ket{u_h}$. A product vector $\ket{a_\bi}$ takes one vector from every copy. It is a spanning vector of $S_{h,l}$ if it takes $\ket{x_h}$ from copy $0$ or $\ket{y^h_l}$ from copy $h$. The two shaded vectors are those for $(h,l)=(2,1)$. The vector $\ket{u_{2,1}}$ of Alice is $\ket{u_2}$ on copy $0$ and $\ket{u^2_1}$ on copy $2$. So it has probability zero together with every product vector that contains a shaded vector.}
\end{figure}

\begin{lemma}\label{lem:copies}
Let $\ket v$ be a nonzero vector of Alice's $n$ systems. Then there are an assignment $s$ and vectors $\ket{u_{h,l}}$ of Alice's $n$ systems, for $1\le h,l\le r$, such that $\langle u_{h,l}|v\rangle\ne0$ and
\begin{equation}
 \bra{u_{h,l},y,y'}\rho^{\otimes n}\ket{u_{h,l},y,y'}=0
 \label{eq:partners}
\end{equation}
for every $\ket y\in S_{h,l}$ and every vector $\ket{y'}$ of Bob's other $n-r-1$ systems.
\end{lemma}
\begin{proof}
We first prove the following statement, which we use twice. Let $\ket w$ be a nonzero vector of several of Alice's systems, and fix one of these systems. Then there is a $j$ such that for every $\ket x\in X_j$ there is a vector $\ket u\in A$ with two properties. First, $\rho\ket{u,x}=0$. Second, the vector $(\bra u\otimes I)\ket w$ of the other systems is nonzero, where $\bra u$ acts on the system that we fixed. To prove the statement, we fix an orthonormal basis of $A$, and we expand $\ket w$ in the product basis of the other systems. The coefficients are vectors of the system that we fixed, and one of them is nonzero. We call it $\ket{w'}$ and its basis vector $\ket\beta$. By Lemma~\ref{lem:induction}(a) there is a $j$ such that every vector in $X_j$ is excluded for $\ket{w'}$. So for every $\ket x\in X_j$ there is a vector $\ket u\in A$ with $\langle u|w'\rangle\ne0$ and $\bra{u,x}\rho\ket{u,x}=0$. Since $\rho\succeq0$, the second equation gives $\rho\ket{u,x}=0$. The vector $(\bra u\otimes I)\ket w$ is nonzero, because its coefficient at $\ket\beta$ is $\langle u|w'\rangle$.

We apply the statement to $\ket v$ and copy $0$. We assign the set that it gives to copy $0$, so its vectors are $\ket{x_1},\dots,\ket{x_r}$. For $1\le h\le r$ we get a vector $\ket{u_h}\in A$ with $\rho\ket{u_h,x_h}=0$ such that $\ket{v_h}=(\bra{u_h}\otimes I)\ket v$ is a nonzero vector of Alice's other $n-1$ systems. Now fix $h$. We apply the statement to $\ket{v_h}$ and copy $h$. We assign the set that it gives to copy $h$, so its vectors are $\ket{y^h_1},\dots,\ket{y^h_r}$. For $1\le l\le r$ we get a vector $\ket{u^h_l}\in A$ with $\rho\ket{u^h_l,y^h_l}=0$ such that $\ket{\gamma_{h,l}}=(\bra{u^h_l}\otimes I)\ket{v_h}$ is a nonzero vector of Alice's other $n-2$ systems.

Let $\ket{u_{h,l}}$ be the product of $\ket{u_h}$ on copy $0$, of $\ket{u^h_l}$ on copy $h$, and of $\ket{\gamma_{h,l}}$ on the other systems. Then $\langle u_{h,l}|v\rangle=\langle\gamma_{h,l}|\gamma_{h,l}\rangle\ne0$. Let $\ket{a_\bi}$ be one of the spanning vectors in Eq.~\eqref{eq:label}, and let $\ket{y'}$ be a vector of Bob's other $n-r-1$ systems. The matrix $\rho^{\otimes n}$ acts as $\rho$ on the two systems of every copy. If $i_0=h$, then the vector $\ket{u_{h,l},a_\bi,y'}$ has the factor $\ket{u_h,x_h}$ on copy $0$, and $\rho$ maps this factor to zero. If $i_h=l$, then it has the factor $\ket{u^h_l,y^h_l}$ on copy $h$, and $\rho$ maps this factor to zero. In both cases $\rho^{\otimes n}\ket{u_{h,l},a_\bi,y'}=0$. The left side of this equation is linear in $\ket{a_\bi}$. So $\rho^{\otimes n}\ket{u_{h,l},y,y'}=0$ for every $\ket y\in S_{h,l}$ and every $\ket{y'}$, and Eq.~\eqref{eq:partners} follows.
\end{proof}

\step{Step 2: a positive matrix with symmetric blocks}
We fix an assignment $s$. Let $H$ be the Gram matrix of the vectors in Eq.~\eqref{eq:basis}, with the entries $H_{\bi\bj}=\langle a_\bi|a_\bj\rangle$. Then $Q=\sum_{\bi,\bj}(H^{-1})_{\bi\bj}\ket{a_\bi}\!\bra{a_\bj}$. For every pair $\bi,\bj$, both $\ket{a_\bi}$ and $\ket{a_\bj}$ are among the spanning vectors of $S_{h,l}$ for $h=i_0$ and $l=j_h$. So we split $Q$ as follows. Let $\mathcal C$ be the set of the $r^2$ pairs $(h,l)$ and one more label $\perp$. We define
\begin{align}
 R_{h,l}&=\frac12\sum_{\bi:\,i_0=h}\ \sum_{\bj:\,j_h=l}(H^{-1})_{\bi\bj}\big(\ket{a_\bi}\!\bra{a_\bj}+\ket{a_\bj}\!\bra{a_\bi}\big),\notag\\
 R_\perp&=I-Q .
 \label{eq:split}
\end{align}
These matrices are real and symmetric, the range of $R_{h,l}$ lies in $S_{h,l}$, and $\sum_{c\in\mathcal C}R_c=I$. In Step~3 we build the Choi matrix of the new map from the blocks $R_cR_{c'}$. The matrix with these blocks is positive semidefinite, but it is invariant under partial transposition only if every block is symmetric. If the $R_c$ were projections, then $R_cR_{c'}$ would be zero for $c\ne c'$, and every block would be symmetric. In general $R_cR_{c'}$ is not symmetric. In the next lemma we replace these blocks by symmetric ones. The difference is the noise that we add.

\begin{lemma}\label{lem:noise}
There is a real symmetric matrix $P$ with blocks $P_{cc'}$, for $c,c'\in\mathcal C$, such that
\begin{enumerate}
 \item[(i)] every block $P_{cc'}$ is a symmetric matrix,
 \item[(ii)] $\sum_{c'\in\mathcal C}P_{cc'}=R_c$ for every $c$,
 \item[(iii)] the range of $P_{cc}$ lies in $S_c$ for every $c=(h,l)$, and $P_{\perp\perp}=I-Q$,
 \item[(iv)] $P\succeq\sum_{c,c'}\ket c\!\bra{c'}\otimes R_cR_{c'}$.
\end{enumerate}
\end{lemma}
\begin{proof}
For every $\bi$, let $\mathcal C_\bi$ be the set of the pairs $c=(h,l)$ for which $\ket{a_\bi}$ is one of the spanning vectors of $S_c$ in Eq.~\eqref{eq:label}. Let
\begin{align}
 K&=\sum_\bi\ \sum_{\{c,c'\}\subseteq \mathcal C_\bi}
 (\ket c-\ket{c'})(\bra c-\bra{c'})\otimes\proj{a_\bi},\notag\\
 P&=\sum_{c\in\mathcal C}\proj c\otimes R_c+\lambda K
 \label{eq:noise}
\end{align}
with a number $\lambda>0$, where the inner sum runs over the sets of two different elements of $\mathcal C_\bi$. The blocks of $K$ are real combinations of the matrices $\proj{a_\bi}$, so (i) holds. The entries of $\ket c-\ket{c'}$ add up to zero, so the blocks in every row of $K$ add up to zero, and (ii) holds. The block $K_{cc}$ contains only matrices $\proj{a_\bi}$ with $c\in\mathcal C_\bi$, and the blocks of $K$ in the row and the column of $\perp$ are zero. So (iii) holds.

For (iv), let $E=\sum_c\proj c\otimes R_c-\sum_{c,c'}\ket c\!\bra{c'}\otimes R_cR_{c'}$. This is a real symmetric matrix, and we must show that $E+\lambda K\succeq0$ for a large $\lambda$. We will show that the range of $E$ lies in the range of $K$. We write a vector on which these matrices act as $\ket z=\sum_c\ket c\otimes\ket{z_c}$. Let $S_\perp$ be the range of $I-Q$. Let $U$ be the set of the vectors $\ket z$ with $\ket{z_c}\in S_c$ for every $c\in\mathcal C$ and $\sum_c\ket{z_c}=0$.

The range of $E$ lies in $U$. Indeed, the part of $E\ket z$ at the label $c$ is $R_c\big(\ket{z_c}-\sum_{c'}R_{c'}\ket{z_{c'}}\big)$. It lies in the range of $R_c$, which lies in $S_c$. These parts add up to zero, because $\sum_cR_c=I$.

The set $U$ lies in the range of $K$. To see this, note that $K$ is a sum of matrices $\proj t$ with $\ket t=(\ket c-\ket{c'})\otimes\ket{a_\bi}$ and $c,c'\in\mathcal C_\bi$, so its range is the span of these vectors $\ket t$. Let $\ket z\in U$. Every $S_c$ with $c\ne\perp$ lies in the range of $Q$. So $\ket{z_\perp}=-\sum_{c\ne\perp}\ket{z_c}$ lies in the range of $Q$ and in the range of $I-Q$, and hence $\ket{z_\perp}=0$. For $c\ne\perp$, the subspace $S_c$ is spanned by the vectors $\ket{a_\bi}$ with $c\in\mathcal C_\bi$, so $\ket{z_c}=\sum_{\bi:\,c\in\mathcal C_\bi}\alpha_{c\bi}\ket{a_\bi}$ with real or complex numbers $\alpha_{c\bi}$. The vectors $\ket{a_\bi}$ are linearly independent and $\sum_c\ket{z_c}=0$, so $\sum_{c\in\mathcal C_\bi}\alpha_{c\bi}=0$ for every $\bi$. A vector $\sum_{c\in\mathcal C_\bi}\alpha_{c\bi}\ket c$ whose coefficients add up to zero is a combination of the differences $\ket c-\ket{c'}$ with $c,c'\in\mathcal C_\bi$. Hence $\ket z=\sum_\bi\big(\sum_{c\in\mathcal C_\bi}\alpha_{c\bi}\ket c\big)\otimes\ket{a_\bi}$ is a combination of the vectors $\ket t$.

So the range of $E$ lies in the range of $K$. If $K=0$, then $E=0$, and (iv) holds. Otherwise let $\Pi$ be the orthogonal projection onto the range of $K$, and let $\mu>0$ be the smallest nonzero eigenvalue of $K$, so that $K\succeq\mu\Pi$. Since $E$ is symmetric, we have $E=\Pi E\Pi\succeq-\|E\|\,\Pi$, where $\|E\|$ is the largest absolute value of an eigenvalue of $E$. So $E+\lambda K\succeq0$ for every $\lambda\ge\|E\|/\mu$.
\end{proof}

\step{Step 3: the map $\Psi$}
Let $q=m^{r+1}$ be the number of assignments, and let $n=q(r+1)$. We divide the $n$ copies into $q$ groups of $r+1$ copies. Let $a=(g,s)$ stand for a group $g$ together with an assignment $s$. For every such $a$, we apply Steps~1 and~2 to the copies of the group $g$ with the assignment $s$. We write $R^a_c$ and $P^a_{cc'}$ for the resulting matrices, extended by the identity on Bob's systems of the other groups. So $R^a_c$ and $R^{a'}_{c'}$ commute if $a$ and $a'$ belong to different groups.

We also choose a unit vector $\ket{e_a}\in\R^q$ for every $a$, such that two conditions hold. First, for every group the $q$ vectors of that group are an orthonormal basis of $\R^q$. Second, whenever we pick one of the vectors from every group, the $q$ vectors that we picked are linearly independent. Such vectors exist. If we choose the $q$ orthonormal bases independently and uniformly at random, then the vectors that we pick are independent and uniformly distributed unit vectors, so they are linearly independent with probability one. We fix one more unit vector $\ket{e_0}\in\R^q$.

Bob's new space $B'$ has an orthonormal basis that consists of one vector $\ket0$ and of the vectors $\ket{a,c}$ for all $a$ and all $c\in\mathcal C$. For basis vectors $\ket\mu,\ket\nu$ we define matrices $W_{\mu\nu}$ on Bob's $n$ systems by $W_{00}=I$, by $W_{0,(a,c)}=W_{(a,c),0}=\langle e_0|e_a\rangle R^a_c$, and by
\begin{equation}
 W_{(a,c),(a',c')}=
 \begin{cases}
 P^a_{cc'}&\text{if }a=a',\\
 \langle e_a|e_{a'}\rangle\,R^a_cR^{a'}_{c'}&\text{if }a\ne a' .
 \end{cases}
 \label{eq:map}
\end{equation}
The map $\Psi$ is
\begin{equation}
 \Psi(Z)=\sum_{\mu,\nu}\tr(W_{\mu\nu}Z)\,\ket\mu\!\bra\nu .
 \label{eq:psi}
\end{equation}
Every $W_{\mu\nu}$ is a real symmetric matrix, and $W_{\nu\mu}=W_{\mu\nu}$. For $a=a'$ this is Lemma~\ref{lem:noise}(i), because $P$ is symmetric. For $a\ne a'$ in the same group we have $\langle e_a|e_{a'}\rangle=0$, and for $a\ne a'$ in different groups the two symmetric matrices $R^a_c$ and $R^{a'}_{c'}$ commute. By Eqs.~\eqref{eq:choi} and~\eqref{eq:psi},
\[
 J_\Psi=\sum_{\mu,\nu}W_{\mu\nu}^T\otimes\ket\mu\!\bra\nu=\sum_{\mu,\nu}W_{\mu\nu}\otimes\ket\mu\!\bra\nu .
\]
Hence $J_\Psi$ is invariant under partial transposition.

The matrix $J_\Psi$ is also positive semidefinite. To see this, consider the matrices $V_0=\ket{e_0}\otimes I$ and $V_{a,c}=\ket{e_a}\otimes R^a_c$. The matrix with the blocks $V_\mu^\dagger V_\nu$ is positive semidefinite. Its blocks are the $W_{\mu\nu}$, except that it has $R^a_cR^a_{c'}$ in the place of $P^a_{cc'}$. By Lemma~\ref{lem:noise}(iv), the matrix with the blocks $W_{\mu\nu}$ is at least as large. This matrix is $J_\Psi$ with its two factors exchanged. So $J_\Psi\succeq0$, and $\Psi$ is completely positive by Fact~\ref{fact:choi}. Finally, from $\sum_cR^a_c=I$ and Lemma~\ref{lem:noise}(ii) we get, for all $a$ and $a'$,
\begin{equation}
 \sum_{c}W_{0,(a,c)}=\langle e_0|e_a\rangle I,\quad
 \sum_{c,c'}W_{(a,c),(a',c')}=\langle e_a|e_{a'}\rangle I .
 \label{eq:sums}
\end{equation}

\step{Step 4: the new sets}
Let $\sigma$ be the reduced matrix of Bob, which we get from $\tilde\rho$ by the partial trace over Alice's $n$ systems. By Eqs.~\eqref{eq:newstate} and~\eqref{eq:psi}, for every vector $\ket u$ of Alice's $n$ systems,
\begin{align}
 \bra{u,\mu}\tilde\rho\ket{u,\nu}&=\tr[\rho^{\otimes n}(\proj u\otimes W_{\mu\nu})],\notag\\
 \bra\mu\sigma\ket\nu&=\tr[\rho_B^{\otimes n}W_{\mu\nu}] .
 \label{eq:entries}
\end{align}
There is one new set $X'$ for every way to pick one assignment $s_g$ for every group $g$. Let $a_g=(g,s_g)$. By the second condition on the vectors $\ket{e_a}$, we can write $\ket{e_0}=\sum_{g=1}^q\beta_g\ket{e_{a_g}}$ with real numbers $\beta_g$. The set $X'$ consists of the vectors $\ket{a_g,(h,l)}$ for $1\le g\le q$ and $1\le h,l\le r$, and of the vector
\begin{equation}
 \ket{x_0}=\ket0-\sum_{g=1}^q\beta_g\sum_{c\in\mathcal C}\ket{a_g,c} .
 \label{eq:x0}
\end{equation}
The inner sum includes $c=\perp$. These $qr^2+1$ vectors are real and linearly independent, and there are $q^q$ sets.

The vector $\ket{x_0}$ is excluded for every nonzero $\ket v$. Indeed, by Eqs.~\eqref{eq:entries} and~\eqref{eq:sums},
\[
 \bra{x_0}\sigma\ket{x_0}
 =\Big\|\ket{e_0}-\sum_g\beta_g\ket{e_{a_g}}\Big\|^2\tr[\rho_B^{\otimes n}]=0 ,
\]
and $\bra{u,x_0}\tilde\rho\ket{u,x_0}\le\langle u|u\rangle\bra{x_0}\sigma\ket{x_0}$ for every $\ket u$.

Now let $\ket v$ be a nonzero vector of Alice's $n$ systems. For every group $g$, we apply Lemma~\ref{lem:copies} to the copies of that group. It gives an assignment $s_g$ and vectors $\ket{u^g_{h,l}}$ of Alice's $n$ systems. We take the set $X'$ of these assignments. Let $c=(h,l)$. By Lemma~\ref{lem:noise}(iii), the matrix $P^{a_g}_{cc}$ is a real combination of matrices $\proj y\otimes\proj{y'}$ with $\ket y\in S_c$. So by Eqs.~\eqref{eq:entries} and~\eqref{eq:partners},
\[
 \bra{u^g_{h,l},a_g,c}\tilde\rho\ket{u^g_{h,l},a_g,c}
 =\tr[\rho^{\otimes n}(\proj{u^g_{h,l}}\otimes P^{a_g}_{cc})]=0 .
\]
Hence every vector in $X'$ is excluded for $\ket v$. This is property (a) of Lemma~\ref{lem:induction} for the new sets.

\step{Step 5: concentrating Bob's state}
It remains to prove property (b). By Eq.~\eqref{eq:x0}, the span of $X'$ contains the vector $\ket0-\sum_g\beta_g\ket{a_g,\perp}$. We want this vector to be close to $\ket0$, and almost all of the weight of $\sigma$ to be on $\ket0$. By Eq.~\eqref{eq:entries}, $\bra0\sigma\ket0=1$, and by Lemma~\ref{lem:noise}(iii),
\[
 \bra{a,\perp}\sigma\ket{a,\perp}=1-\prod_{h=0}^r\tr[Q_{s_h}\rho_B]\le(r+1)\,\epsilon
\]
for every $a=(g,s)$, where we used property (b) for $\rho$. Let $L$ be the diagonal matrix with $L\ket0=\ket0$, $L\ket{a,\perp}=\tau\ket{a,\perp}$ and $L\ket{a,(h,l)}=\delta\ket{a,(h,l)}$, where $\tau=\epsilon^{-1/4}$ and $\delta>0$ is so small that $\delta^2\tr\sigma\le\epsilon$. Our last map is
\[
 \Theta_{k+1}(Z)=L\,\Psi(Z)\,L .
\]
It is completely positive, and its Choi matrix $(I\otimes L)J_\Psi(I\otimes L)$ is invariant under partial transposition by Fact~\ref{fact:ipt}(b), because $L$ is real and diagonal. The new sets are the sets $L^{-1}X'$. With $\Theta_{k+1}$ in the place of $\Psi$, the matrix $\tilde\rho$ becomes $(I\otimes L)\tilde\rho(I\otimes L)$, which is proportional to the Choi matrix of $G'$. So a vector $L^{-1}\ket x$ is excluded for $\ket v$ in the new matrix exactly when $\ket x$ is excluded for $\ket v$ in $\tilde\rho$, and property (a) still holds.

The reduced matrix of Bob is now $M=L\sigma L$. Its diagonal entry at $\ket0$ is $1$, so the new composition is not zero. Its entry at each of the $q^2$ vectors $\ket{a,\perp}$ is at most $\tau^2(r+1)\epsilon=(r+1)\sqrt\epsilon$, and its other diagonal entries add up to at most $\epsilon$. So $\tr M$ tends to $1$ as $\epsilon$ tends to zero. The span of $L^{-1}X'$ contains the vector
\[
 \ket z=\ket0-\tau^{-1}\sum_g\beta_g\ket{a_g,\perp} ,
\]
which tends to $\ket0$, because the numbers $\beta_g$ do not depend on $\epsilon$. Let $\ket{\hat z}=\ket z/\sqrt{\langle z|z\rangle}$, and let $Q'$ be the orthogonal projection onto this span. Then $Q'\succeq\proj{\hat z}$, so
\[
 \tr(Q'M)\ge\bra{\hat z}M\ket{\hat z}=\big\|\sqrt M\,\ket{\hat z}\big\|^2 .
\]
We have $\|\sqrt M\,\ket0\|=1$. The largest eigenvalue of $M$ is at most $\tr M$, so $\|\sqrt M(\ket{\hat z}-\ket0)\|\le\sqrt{\tr M}\,\|\ket{\hat z}-\ket0\|$, which tends to zero. Hence $\tr(Q'M)$ tends to $1$. So the weight $\tr[(I-Q')M]/\tr M$ outside the span tends to zero, for each of the $q^q$ sets. So for every $\epsilon'>0$ we can choose $\epsilon$ so small that property (b) holds with $\epsilon'$ for the $k+1$ maps. The number $q^q$ of the new sets, the number $qr^2+1$ of their vectors, and the new dimensions do not depend on $\epsilon$. This proves Lemma~\ref{lem:induction} for $k+1$ maps.

\fi

\step{One channel iterated $k$ times}
We now prove our main result. We restate it for convenience. The channel $\Phi_p$ is defined in Eq.~\eqref{eq:phip}.

\mainthm*

\begin{figure}[!ht]
\centering
\begin{tikzpicture}[font=\footnotesize,>=stealth,x=0.97cm,y=1cm]
 \node at (-0.1,4.0) {(a)};
 \node[draw,minimum width=9mm,minimum height=6mm] (S0) at (0.75,3.3) {$\C^{d_0}$};
 \node[draw,minimum width=9mm,minimum height=6mm] (S1) at (2.45,3.3) {$\C^{d_1}$};
 \node[draw,minimum width=9mm,minimum height=6mm] (S2) at (4.15,3.3) {$\C^{d_2}$};
 \node (Sd) at (5.3,3.3) {$\cdots$};
 \node[draw,minimum width=9mm,minimum height=6mm] (Sk) at (6.55,3.3) {$\C^{d_k}$};
 \node (Z) at (7.8,3.3) {$0$};
 \draw[->] (S0) -- node[above] {$\Theta_1$} (S1);
 \draw[->] (S1) -- node[above] {$\Theta_2$} (S2);
 \draw[->] (S2) -- (Sd);
 \draw[->] (Sd) -- node[above] {$\Theta_k$} (Sk);
 \draw[->] (Sk) -- (Z);
 \node at (-0.1,2.4) {(b)};
 \node at (1.4,2.4) {input $Z$};
 \node at (6.95,2.4) {output $N(Z)$};
 \foreach \y/\l in {1.6/1,0.8/2,0.0/3}{
  \node[anchor=east] at (0.8,\y) {block \l};
  \node[draw,minimum width=9mm,minimum height=6mm] (Z\l) at (1.4,\y) {$Z_\l$};
 }
 \node[draw,circle,inner sep=1.5pt] (Y) at (3.3,1.6) {$Y$};
 \draw[->] (Z1) -- (Y);
 \draw[->] (Z2.east) -- node[below right=-1pt,pos=0.45] {$-\tr(Z_2)\,I_b/b$} (Y);
 \node[draw,minimum width=25mm,minimum height=6mm] (O1) at (6.95,1.6) {$\Theta(Y)$};
 \node[draw,minimum width=25mm,minimum height=6mm] (O2) at (6.95,0.8) {$0$};
 \node[draw,minimum width=25mm,minimum height=6mm] (O3) at (6.95,0.0) {$-\tr[\Theta(Y)]\,I_{b'}/b'$};
 \draw[->] (Y) -- node[above,pos=0.4] {$\Theta$} (O1);
 \fill (5.1,1.6) circle (1.2pt);
 \draw[->] (5.1,1.6) |- (O3);
 \node[left] at (5.1,0.4) {trace};
 \node[gray] at (2.75,0.0) {not used};
\end{tikzpicture}
\caption{\label{fig:channel}The two maps in the proof of Theorem~\ref{thm:main}. (a) The map $\Theta$ acts on the direct sum of the spaces $\C^{d_0},\dots,\C^{d_k}$. It moves the content of every space to the next one with the maps $\Theta_1,\dots,\Theta_k$ of Lemma~\ref{lem:chain}, and the content of the last space is lost. So $\Theta^k$ takes the first space to the last one, and $\Theta^{k+1}=0$. (b) The map $N$ of Eq.~\eqref{eq:root} on its three blocks, of the sizes $b$, $b$, and $b'$. The first block carries $\Theta$. The second block is read but not written: its trace is subtracted, so that $N(I)=0$. The third block is written but not read: it receives minus the trace of the first output block, so that $\tr N(Z)=0$. When $N$ acts again, the matrix $\Theta(Y)$ takes the place of $Y$.}
\end{figure}

\begin{proof}
\emph{The map $\Theta$.} Let $\Theta_1,\dots,\Theta_k$ be the maps of Lemma~\ref{lem:chain}, and let $n_0=d_0+\dots+d_k$. We write $\C^{n_0}=\C^{d_0}\oplus\dots\oplus\C^{d_k}$, and $Z_{ii}$ for the diagonal block of $Z\in M_{n_0}$ on $\C^{d_i}$. We define a map $\Theta$ on $M_{n_0}$ by
\begin{equation}
 \Theta(Z)=0\oplus \Theta_1(Z_{00})\oplus\dots\oplus \Theta_k(Z_{k-1,k-1}) .
 \label{eq:ladder}
\end{equation}
This map moves the content of every space to the next one [Fig.~\ref{fig:channel}(a)]. So $\Theta^k(Z)=0\oplus\dots\oplus0\oplus G(Z_{00})$ and $\Theta^{k+1}=0$. The map $\Theta$ is completely positive. Its Choi matrix is the direct sum of the Choi matrices of the $\Theta_i$ and of zero blocks, so it is invariant under partial transposition by Fact~\ref{fact:ipt}(b). We multiply all the maps $\Theta_i$ by the same positive number, so that
\begin{equation}
 \tr J_\Theta=1 .
 \label{eq:scale}
\end{equation}
From now on, $\Theta_i$ and $G$ are these rescaled maps. We fix them once for every $k$. The matrix $J_G$ changes only by a positive factor, so it is still entangled.

Let $J_{\rm in}$ be the partial trace of $J_\Theta$ over its second factor, and let $J_{\rm out}$ be the partial trace over its first factor. By Eq.~\eqref{eq:choi}, for every matrix $Z$,
\begin{equation}
 \Theta(I)=J_{\rm out}\quad\text{and}\quad\tr\Theta(Z)=\tr(J_{\rm in}^TZ) .
 \label{eq:marginals}
\end{equation}
Both $J_{\rm in}$ and $J_{\rm out}$ are positive semidefinite with trace one, so $J_{\rm in}\preceq I$ and $J_{\rm out}\preceq I$. By Fact~\ref{fact:ipt}(a), both are real and symmetric, so $J_{\rm in}^T=J_{\rm in}$.

\emph{The channel.} We want to add the action of $\Theta$ to the channel $\D$ without changing the trace or the image of the identity. For this we use two more blocks. Let $d\ge\max\{9,3n_0\}$ be an integer, let $b=\lfloor d/3\rfloor$, and let $b'=d-2b$. Then $b\ge n_0$, $b\ge3$, and $b\le b'\le b+2$. We extend $\Theta$ to $M_b$: it acts on the upper left $n_0\times n_0$ corner of its input as in Eq.~\eqref{eq:ladder} and ignores the rest. We write $\C^d=\C^b\oplus\C^b\oplus\C^{b'}$, and $Z_1,Z_2,Z_3$ for the diagonal blocks of $Z\in M_d$ on these three spaces. We define
\begin{align}
 Y&=Z_1-\frac{\tr Z_2}{b}\,I_b,\notag\\
 N(Z)&=\Theta(Y)\oplus0\oplus\Big(-\frac{\tr \Theta(Y)}{b'}\Big)I_{b'},
 \label{eq:root}\\
 \Phi&=\D+\tfrac14N .\notag
\end{align}
Figure~\ref{fig:channel}(b) shows the map $N$. The third block has the size $b'$ instead of $b$ only because $d$ need not be a multiple of three. The first block carries the map $\Theta$. The map $N$ reads the second block but does not write to it, and with it $Y=0$ for $Z=I_d$. So $N(I_d)=0$. The map $N$ writes to the third block but does not read it, and with it $\tr N(Z)=0$ for every $Z$. So $\Phi$ is unital and preserves the trace. A similar perturbation of the completely depolarizing channel by a nilpotent map appears in the construction of roots of this channel by Ahlbrecht, Richter, and Werner~\cite[Theorem~3.4]{arw}, and of roots of other channels by Bhat, Hillier, Mallick, and Vijaya Kumar~\cite[Lemma~3.4 and Theorem~3.12]{roots}.

\emph{Powers.} The first block of $N(Z)$ is $\Theta(Y)$ and its second block is zero. So when we apply $N$ again, the matrix $\Theta(Y)$ takes the place of $Y$. By induction,
\begin{equation}
 N^j(Z)=\Theta^j(Y)\oplus0\oplus\Big(-\frac{\tr \Theta^j(Y)}{b'}\Big)I_{b'}
 \label{eq:npowers}
\end{equation}
for every $j\ge1$, and in particular $N^{k+1}=0$. Since $\tr N(Z)=0$ and $N(I_d)=0$, we have $\D\circ N=N\circ\D=0$. By Eq.~\eqref{eq:phip}, $\Phi_p=\D+(p/4)N$. With $\D\circ\D=\D$ we get
\begin{equation}
 \Phi_p^j=\D+(p/4)^j\,N^j\qquad(j\ge1).
 \label{eq:powers}
\end{equation}
For $j=k+1$ this is statement~(b), for every $p$.

\emph{$\Phi$ is a PPT channel.} Let $\omega=I_b/b$ be the maximally mixed state on the second block, and let $\eta=I_{b'}/b'$ be the maximally mixed state on the third block. We extend every matrix by zero outside its block, so $\tr(\omega Z)=\tr(Z_2)/b$ and $Y=Z_1-\tr(\omega Z)\,I_b$. By Eqs.~\eqref{eq:scale} and~\eqref{eq:marginals},
\begin{align*}
 \Theta(Y)&=\Theta(Z_1)-\tr(\omega Z)\,J_{\rm out},\\
 \tr\Theta(Y)&=\tr(J_{\rm in}Z)-\tr(\omega Z) .
\end{align*}
By Eq.~\eqref{eq:root}, the first block of $N(Z)$ is $\Theta(Y)$ and its third block is $-\tr[\Theta(Y)]\,\eta$. By Eq.~\eqref{eq:choi}, the map $Z\mapsto\tr(\omega Z)\,J_{\rm out}$ has the Choi matrix $\omega^T\otimes J_{\rm out}=\omega\otimes J_{\rm out}$, and the same holds for the other terms. So
\[
 J_N=J_\Theta-\omega\otimes J_{\rm out}-J_{\rm in}\otimes\eta+\omega\otimes\eta .
\]
In the first factor, $J_\Theta$ and $J_{\rm in}$ act on the first block and $\omega$ acts on the second. In the second factor, $J_\Theta$ and $J_{\rm out}$ act on the first block and $\eta$ acts on the third. Every term is invariant under partial transposition, because $\omega$, $\eta$, $J_{\rm in}$, and $J_{\rm out}$ are real and symmetric. The first and the last term are positive semidefinite. The other two terms act on different blocks. Each of them is at least $-I/b$ on its blocks, because $J_{\rm out}\preceq I$, $J_{\rm in}\preceq I$, and $b'\ge b$. So $J_N\succeq-I/b$. We have $J_\D=I/d$, and $d\le3b+2<4b$ because $b\ge3$. Hence
\[
 J_\Phi=\frac Id+\frac14J_N\succeq\Big(\frac1d-\frac1{4b}\Big)I\succ0 .
\]
So $\Phi$ is completely positive by Fact~\ref{fact:choi}, and its Choi matrix is invariant under partial transposition. Hence $\Phi$ is a PPT channel by Fact~\ref{fact:ipt}(c).

\emph{Entanglement after $k$ iterations.} Let $\Pi_0$ and $\Pi_k$ be the projections of $\C^d$ onto the subspaces $\C^{d_0}$ and $\C^{d_k}$ of its first block. If $Z$ is supported on $\C^{d_0}$, then $Y=Z$, and by Eq.~\eqref{eq:npowers} we have $\Pi_kN^k(Z)\Pi_k=G(Z)$. With Eq.~\eqref{eq:powers} we get
\begin{equation}
 (\Pi_0\otimes\Pi_k)\,J_{\Phi_p^k}\,(\Pi_0\otimes\Pi_k)=\frac Id+\Big(\frac p4\Big)^{k}J_G ,
 \label{eq:corner}
\end{equation}
where $I$ is now the identity on $\C^{d_0}\otimes\C^{d_k}$. The separable matrices form a closed set (Fact~\ref{fact:closed}), and $J_G$ is entangled by Lemma~\ref{lem:chain}. So there is an $\epsilon_k>0$ such that $J_G+tI$ is entangled for $0\le t\le\epsilon_k$. Let
\[
 C_k=\max\{9,\ 3n_0,\ 4^k/\epsilon_k\} .
\]
The numbers $n_0$ and $\epsilon_k$ depend only on the maps $\Theta_i$ that we fixed for $k$, and every $d\ge C_k$ is large enough for our construction. Suppose that $d\,p^k\ge C_k$. The matrix in Eq.~\eqref{eq:corner} equals $(p/4)^k(J_G+tI)$ with $t=4^k/(dp^k)\le\epsilon_k$, so it is entangled. A product of local projections maps separable matrices to separable matrices. So $J_{\Phi_p^k}$ is entangled, and statement~(a) follows from Fact~\ref{fact:eb}.
\end{proof}

The Choi matrix of our channel $\Phi$ is positive definite and invariant under partial transposition, so it is real by Fact~\ref{fact:ipt}(a). We can also choose it with rational entries. For this, before we fix $C_k$, we add a small multiple of the identity to every $J_{\Theta_i}$, and we replace the result by a nearby rational matrix that is invariant under partial transposition. The trace of $J_\Theta$ is then rational, so the rescaling for Eq.~\eqref{eq:scale} keeps all entries rational. The Choi matrix of the composition stays entangled, because the separable matrices form a closed set (Fact~\ref{fact:closed}). Since $J_\Phi$ is real, $\Phi$ is also a channel of quantum theory over the real numbers~\cite{real}, where a separable state is a mixture of real product states. Statements (a) and (b) hold there as well. Indeed, a mixture of real product states is in particular a mixture of product states, and $\D$ prepares a mixture of real basis states.

\section{Discussion}\label{sec:discussion}
\step{The dimension that is needed}
By Theorem~\ref{thm:main}, the $k$ noisy iterations can preserve entanglement in every dimension $d\ge C_kp^{-k}$. No channel, PPT or not, can do this in a dimension of smaller order.

\begin{theorem}[Lami and Giovannetti~\cite{lg}]\label{thm:lower}
Let $\Phi$ be a channel on $M_d$, let $k\ge1$ be an integer and let $0<p\le1$. If $\Phi_p^k$ is not entanglement breaking, then $d>p^{-k}-1$.
\end{theorem}
\begin{proof}
Let $\Delta_p(Z)=pZ+(1-p)\,\D(Z)$. Since $\D\circ\Phi=\D$, we have $\Phi_p=\Delta_p\circ\Phi$. Lami and Giovannetti proved that the entanglement-breaking index of such a composition is at most the index of $\Delta_p$~\cite[Proposition~1 and Example~3]{lg}. We have $\Delta_p^k=\Delta_{p^k}$, and this channel is entanglement breaking if $p^k\le1/(d+1)$~\cite[Eq.~(33)]{lg}. So if $\Phi_p^k$ is not entanglement breaking, then $p^k>1/(d+1)$.
\end{proof}

For the identity channel with $d\ge2$ we have $\Phi_p^k=\Delta_{p^k}$, so this bound cannot be improved in general. By Theorems~\ref{thm:main} and~\ref{thm:lower}, for fixed $k$ the smallest dimension in which $k$ noisy iterations of a PPT channel can preserve entanglement is of order $p^{-k}$ as $p$ tends to zero.

\step{The index of the noisy channel}
By changing only the noise, we get every index from $1$ to $k+1$. Fix $d\ge C_k$ and the channel $\Phi$ of Theorem~\ref{thm:main}. By Eq.~\eqref{eq:powers},
\begin{equation}
 \Phi_p^j=p^j\,\Phi^j+(1-p^j)\,\D\qquad(j\ge1).
 \label{eq:mix}
\end{equation}
By Facts~\ref{fact:closed} and~\ref{fact:eb}, the entanglement-breaking channels form a closed convex set, and it contains $\D$. Hence for every $j$ there is a threshold $p_j$ such that $\Phi_p^j$ is entanglement breaking exactly when $p\le p_j$. We have $p_j>0$ by Theorem~\ref{thm:lower}, $p_j<1$ for $j\le k$ because $\Phi^k$ is not entanglement breaking, and $p_{k+1}=1$. By Eq.~\eqref{eq:mix} and $\Phi\circ\D=\D$, we have $\Phi\circ\Phi_{p_j}^j=\Phi_q^{j+1}$ with $q=p_j^{j/(j+1)}$. This channel is entanglement breaking, so $p_{j+1}\ge q>p_j$ for $j\le k$. Hence, for $0<p\le1$, the index of $\Phi_p$ is $j$ exactly when $p_{j-1}<p\le p_j$, where $p_0=0$.

\step{Entanglement swapping}
We return to the stations of the PPT-squared conjecture, now with $k+1$ stations in a row. We choose the links so that no secret key can be distilled from any of them. Let $\Phi$ be the channel of Theorem~\ref{thm:main} for $2k$ iterations, with $d\,p^k\ge C_{2k}$, and let $\Psi=\Phi_{\sqrt p}\circ\Phi_{\sqrt p}$, which equals $p\,\Phi^2+(1-p)\,\D$ by Eq.~\eqref{eq:mix}. The channel $\Psi^k=\Phi_{\sqrt p}^{2k}$ is not entanglement breaking, so neither is $\Psi$, and $\Psi^{k+1}=\D$.

Let every two neighboring stations share a state $J_\Psi/d$, where the left station holds the first system of Eq.~\eqref{eq:choi} and the right station holds the second. The $k$ states are prepared independently. Every intermediate station projects its two systems onto the maximally entangled state $\sum_{i=1}^d\ket{i,i}/\sqrt d$, as in entanglement swapping~\cite{swap}. By Eq.~\eqref{eq:choi}, a successful projection leaves the two outer systems in the Choi state of the composed channel, and it succeeds with probability $d^{-2}$~\cite[Lemma~S1]{dbh}. So with probability $d^{-2(k-1)}$ the two end stations share the state $J_{\Psi^k}/d$. This state and the state of every link are PPT and entangled, so they are bound entangled~\cite{hhh}. Both $\Psi$ and $\Psi^k$ are compositions of two PPT channels. By a theorem of Das, B\"auml, and Horodecki, no secret key can be distilled from the Choi state of such a composition~\cite[Theorems~1 and~S2]{dbh}. See also Refs.~\cite{hekey,blakaj}. With one more link and the same projections, on success the two ends share the product state $I/d\otimes I/d$.

\ifproofinline\else
\section*{Appendix: Proof of Lemma~\ref{lem:chain}}
We restate Lemma~\ref{lem:chain} for convenience.

\chainlemma*

\fi

\bibliographystyle{apsrev4-2}
\bibliography{paper}
\end{document}